\documentclass[11pt,a4paper]{article}

\usepackage[T1]{fontenc}
\usepackage[utf8]{inputenc} 
\usepackage{graphicx}
\usepackage{amsmath,amssymb}
\usepackage{cite}
\usepackage{xcolor}
\usepackage[colorlinks=true,linkcolor=blue,citecolor=blue,urlcolor=blue]{hyperref}
\usepackage{orcidlink}
\usepackage{QCDEX2026}
\usepackage{indentfirst}
\usepackage[english]{babel}   
\usepackage{microtype}       
\def\amuHVP{a_\mu^{\rm HVP}}

\begin{document}

\noindent\includegraphics[width=0.4\textwidth]{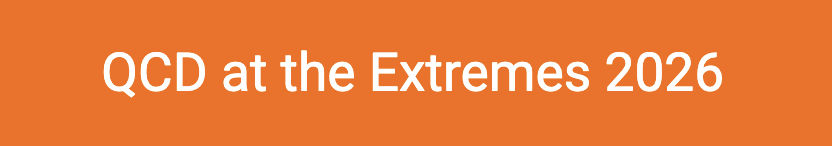}\par
\vspace{0.6em}
\begin{center}
  {\LARGE\bfseries Perturbative QCD and data for $R(s)$ below open charm\par}
  \vspace{0.8em}
  {\large
   Diogo Boito$^{1}$\,\orcidlink{0000-0002-4426-7984}
    \quad and\quad Marcelle Caram$^{1,*}$\,\orcidlink{0000-0002-8847-0159}\par}
  \vspace{0.5em}
  {\small
    $^{1}$Instituto de Física de São Carlos, Universidade de São Paulo,\\
CP 369, 13560-970, São Carlos, SP, Brazil\par}
  \vspace{0.35em}
  {\small $^{*}$Corresponding author: \href{mailto:marcellecaram@usp.br}{marcellecaram@usp.br}\par}
  \vspace{0.35em}
  {\small\itshape refereed by the conveners of QCDEX2026\par}
\end{center}
\vspace{0.5em}

\begin{abstract}
We review the theoretical description of $R_{uds}(s)$, the inclusive hadronic ratio below the open-charm threshold, including perturbative QCD (pQCD), electromagnetic and strange-quark mass corrections, and quark-hadron duality violations (DVs). Using the Borel transform and renormalon content of the series, we assess pQCD from three perspectives: full QCD with higher-order estimates, the large-$\beta_0$ limit, and the renormalon-free gluon-condensate scheme. We find no indication of convergence issues within the usual asymptotic-series framework. DVs are sizable up to 2.5 GeV and negligible above $2.8$~GeV. The available $R_{uds}$ data sets are mutually compatible, and their combination agrees with theory within $2.4\sigma$, both locally and for $\amuHVP$, whereas the BESIII results lie more than $3\sigma$ above the prediction.
\end{abstract}


\section{Introduction}
One of the most important quantities in QCD is the ratio of the inclusive hadronic to the muonic cross sections in $e^+e^-$ annihilation, $R(s)$,
\begin{equation}
  R(s) =\frac{3s}{4\pi\alpha_{\rm EM}^2}\,\sigma^{(0)}(e^+e^-\to {\rm hadrons}(+\gamma)),
\end{equation}
where $\alpha_{\rm EM}$ is the electromagnetic (EM) coupling and $\sigma^{(0)}$ stands for the bare, photon-inclusive cross section, i.e., excluding vacuum polarization effects. Experimental determinations of $R(s)$ provide valuable information on the charm- and bottom-quark masses~\cite{Chetyrkin:2009fv}, as well as on the strong coupling, $\alpha_s$~\cite{ Boito:2018yvl, Boito:2020lyp}, but their most prominent application is the data-driven determination of the hadronic vacuum polarization (HVP) contribution to the anomalous magnetic moment of the muon, $\amuHVP$, obtained from $R(s)$ through a dispersive integral~\cite{Aliberti:2025beg}.

The most recent and most precise measurements of $R_{uds}$, i.e., $R(s)$ below the open-charm threshold, released in 2021 by the BESIII collaboration~\cite{BESIII:2021wib}, lie systematically above the perturbative QCD (pQCD) prediction. Besides being in tension with theory, the BESIII data are also significantly higher than earlier measurements, in particular those of KEDR~\cite{KEDR:2018hhr}.

Here we summarize the analysis of Ref.~\cite{Boito:2025qfz}, in which we addressed the aforementioned tension by, first, scrutinizing the reliability of the pQCD description of $R_{uds}$. Small quark-mass corrections and residual quark-hadron duality violation (DV) effects were then included, with a reliable estimate of their uncertainties. The perturbative series was studied through its Borel transform and renormalon content~\cite{Beneke:1998ui,Beneke:2008ad,Beneke:2012vb,Boito:2020hvu} from three perspectives: full QCD with higher-order estimates, the large-$\beta_0$ limit of QCD, and the renormalon-free (RF) gluon-condensate (GC) scheme. Turning to the experimental side, we combined the available data sets in order to assess their mutual compatibility, as well as their agreement with the theoretical predictions, both for $R_{uds}$ itself and for the corresponding contributions to $\amuHVP$. As an additional consistency check, we also extracted $\alpha_s$ from data.

\section{Theoretical framework}
The optical theorem allows one to write $R(s)$ in terms of the imaginary part of the correlator of two EM currents, 
$\Pi_{\rm EM}(s)$, as 
\begin{equation}
R(s) = 12\pi\,{\rm Im}\,\Pi_{\rm EM}(s+i0)=12\pi^2\rho_{\rm EM}(s), 
\end{equation}
where $\rho_{\rm EM}(s)$ is the EM spectral function. 
It is convenient to also work with the Adler function,
\begin{equation}
    D(q^2)=-q^2\frac{d\Pi(q^2)}{dq^2}=\frac{N_c}{12\pi^2}\left[1+\widehat{D}(q^2)\right],
\end{equation}
where $N_c$ is the number of colors, $\Pi(q^2)$ is the non-singlet vector correlator and we have defined the reduced Adler function, $\widehat{D}(q^2)$, which starts at $\mathcal{O}(\alpha_s)$. Singlet contributions are proportional to $(\sum_q Q_q)^2$, so that they vanish for $q=u, d, s$ in the massless limit and only the non-singlet correlator contributes to $R_{uds}$. The reduced spectral function, $\widehat\rho(s)$, defined analogously, can be obtained from $\widehat{D}$ through an integration in the complex plane, namely
\begin{equation}
    \widehat \rho(s)= \frac{1}{2\pi i}\int\limits_{s+i0}^{s-i0}ds^\prime \, \frac{\widehat D(s^\prime)}{s^\prime} = \frac{1}{2\pi i} \oint\limits_{|x|=1} \frac{dx}{x}\, \widehat D(sx). 
    \label{Eq:adler_rho}
\end{equation}

Besides the parton-model result, the dominant contribution to $\rho(s)$, and hence to $R(s)$, comes from the purely perturbative series. 
The perturbative expansion of $\widehat{D}(q^2)$ is
\begin{equation}
    \widehat D_{\rm pert}(q^2) =  \sum\limits_{n = 1}^{\infty}a_s^n(\mu^2)
\sum\limits_{k = 1}^{n+1 }{k\, c_{n,k}\left[\log\left(\frac{-q^2}{\mu^2} \right)\right]^{k-1}},
\label{eq:Adler-expansion}
\end{equation}
where $a_s(\mu^2)\equiv \alpha_s(\mu^2)/\pi$ and the coefficients $c_{n,1}$ are known analytically up to five loops~\cite{Baikov:2008jh,Herzog:2017dtz}, i.e., up to $c_{4,1}$, while the $c_{n,k>1}$ follow from renormalization-group invariance.

In addition to the purely perturbative series, $R_{uds}$ receives EM corrections, small strange-quark mass corrections and DV contributions, so that we decompose it as
\begin{equation}\label{eq:RudsNLO}
R_{uds}(s) = 12\pi^2 \rho_{\rm EM}(s) = N_c \sum_{q=u,d,s} Q_q^2\left(1+\delta^{(0)}_{\alpha_s}+\delta_{\rm EM}+\delta_{m_q^2}+\delta_{\rm DVs}\right).
\end{equation}
Here, $\delta^{(0)}_{\alpha_s}$ collects the massless perturbative corrections, while $\delta_{\rm EM}$, $\delta_{m_q^2}$ and $\delta_{\rm DVs}$ denote, respectively, the leading EM correction, the quark-mass correction and the DV contribution.

Finally, the contribution to $\amuHVP$ from the energy interval $s_1 \leq s \leq s_2$ can be expressed in terms of $R(s)$ as
\begin{equation}
    \amuHVP[s_1;s_2] = \frac{\alpha_{\rm EM}^2}{3\pi^2}\int_{s_1}^{s_2} \frac{ds}{s}\,K(s)R(s),
    \label{Eq:amu_hvp_final}
\end{equation}
where $K(s)$ is the well-known QED kernel function~\cite{Brodsky:1967sr}.

\section{Perturbative corrections}
\subsection{The fixed-order series}
When Eq.~(\ref{eq:Adler-expansion}) is inserted in Eq.~(\ref{Eq:adler_rho}), one must decide how to set the renormalization scale along the contour. The standard choice is Fixed-Order Perturbation Theory (FOPT), in which $\mu^2=s$. For $N_f=3$ and up to $\alpha_s^5$, the FOPT series reads
\begin{equation}
\delta^{(0)}_{\alpha_s}(s)= a_s(s) + 1.6398\,a_s^2(s)-10.284\,a_s^3(s)-106.88\,a_s^4(s)+(c_{5,1}-779.58)\,a_s^5(s)+\cdots.\label{eq:delta0-QCD-c51}
\end{equation}
For the first unknown coefficient we adopt $c_{5,1}=280\pm140$, a range that covers the estimates available in the literature~\cite{Baikov:2008jh,Beneke:2008ad,Boito:2018rwt,Caprini:2019kwp}.
At $s=(2~{\rm GeV})^2$, with $\alpha_s(4~\rm GeV^2)=0.2949(61)$~\cite{Boito:2025qfz, ParticleDataGroup:2024cfk},
splitting the contributions order by order, one finds
\begin{equation}
\delta^{(0)}_{\alpha_s}(4~{\rm GeV}^2) = 0.09387 + 0.01445 - 0.008506 - 0.008298 - 0.0036(10)_{c_{5,1}} + \cdots .
\label{eq:delta0-num}
\end{equation}
Two features deserve attention: the known coefficients are negative from the third order on, and the third- and fourth-order terms are of similar magnitude. In other moments of the Adler function, the latter behavior is often a symptom of a strong sensitivity to the gluon-condensate renormalon, which leads to a run-away series~\cite{Beneke:2012vb,Boito:2020hvu}. To verify whether this is the case here, one must investigate the large-order behavior. 

The series is expected to be divergent and, at best, asymptotic, so we analyze it through its Borel transform. The singularities of the Borel transform, called renormalons, govern the higher-order behavior of~the series~\cite{Beneke:1998ui}.
The Borel transform is not known in full QCD, but a very useful laboratory~is provided by the large-$\beta_0$ limit~\cite{Beneke:1998ui}.~In a nutshell, one takes $N_f\to-\infty$ while keeping $N_f\alpha_s\sim\mathcal{O}(1)$,\footnote{Such that the first coefficient of the $\beta$-function remains positive.} and the effect of gluon self-interactions on the running of the coupling is effectively introduced by naive non-abelianization~\cite{Broadhurst:1994se}. In this limit the series is known to all orders and the Borel transform of the Adler function reads~\cite{Broadhurst:1992si}
\begin{equation}
    B[\widehat D_{L\beta_0}](u)=\frac{32}{3\pi}\left(\frac{Q^2}{\mu^2}\right)^{-u}\frac{e^{-Cu}}{(2-u)}\sum_{k=2}^{\infty}\frac{(-1)^k\,k}{\left[k^2-(1-u)^2\right]^2},
    \label{eq:BorelLb0}
\end{equation}
where $Q^2=-q^2$, $u$ is the Borel variable and $C$ is a scheme-dependent constant ($C=-5/3$ in the $\overline{\rm MS}$ scheme).
The Borel-transformed spectral function is easily obtained, and in FOPT it reads~\cite{Boito:2025qfz}
\begin{equation}
    B[\widehat\rho_{{\rm FO},L\beta_0}](u)=\frac{\sin(\pi u)}{\pi u}\,B[\widehat D_{L\beta_0}](u).
    \label{eq:Borel_rho}
\end{equation}
The GC renormalon at $u=2$ is completely removed by the factor $\sin(\pi u)$, while all other double poles become simple poles. The spectral function is thus much less singular than the Adler function itself and it is free from the renormalon responsible for the run-away behavior mentioned above~\cite{Beneke:2012vb,Boito:2020hvu}. One can reconstruct the large-$\beta_0$ series from Eq.~(\ref{eq:Borel_rho}),
\begin{equation}
    \delta^{(0)}_{\alpha_s,L\beta_0}(s)=a_s(s)+1.56\,a_s^2(s)-0.944\,a_s^3(s)-52.9\,a_s^4(s)-283\,a_s^5(s)-2241\,a_s^6(s)+\cdots,
    \label{eq:delta0_Lb0}
\end{equation}
which reproduces very well the second-order QCD coefficient and the signs of the other known terms in Eq.~(\ref{eq:delta0-QCD-c51}). Moreover, the fifth-order coefficient has the same sign and order of magnitude as our estimate in QCD.

In QCD, after changing to the C scheme for $\alpha_s$~\cite{Boito:2016pwf}, and with an adequate modified Borel transform, Eq.~(\ref{eq:Borel_rho}) retains its form~\cite{Boito:2020lyp}, so that the same partial cancellation of singularities is expected to be at work.

\subsection{Contour-improved perturbation theory and the renormalon-free GC scheme}
The second most common prescription is Contour-Improved Perturbation Theory (CIPT), in which $\mu^2=-sx$ and the running of the coupling is resummed along the contour.
For a long time, results obtained in FOPT and CIPT were incompatible. 
This is because, in CIPT, the partial cancellation provided by the factor $\sin({\pi u})$ in Eq.~(\ref{eq:Borel_rho}) does not take place: the series retains the full sensitivity to the infrared (IR) renormalons, and its Borel sum differs from that of FOPT, an effect dominated by the GC renormalon~\cite{Benitez-Rathgeb:2022yqb, Benitez-Rathgeb:2022hfj}.

A practical solution is to employ the RF GC scheme~\cite{Benitez-Rathgeb:2022yqb,Benitez-Rathgeb:2022hfj}, in which the GC is redefined, order by order, by subtracting from it the series generated by the $u=2$ renormalon.
Instead of the usual CIPT, we employ its counterpart in the RF GC scheme, which we call RF-CIPT (see Ref.~\cite{Boito:2025qfz}).
The RF-CIPT series at $s=(2~{\rm GeV})^2$ reads
\begin{equation}
\delta^{(0)}_{\alpha_s,\text{RF-CIPT}}(4~{\rm GeV}^2) = 0.07559 + 0.006716 + 0.001795 + 0.001258 + 0.000884(75)_{c_{5,1}}+\cdots.
\label{eq:RFCIPT-num}
\end{equation}
Its terms have a fixed sign and decrease systematically: although it looks very different from Eq.~(\ref{eq:delta0-num}), this series approaches the same true value in a different way.

\subsection{Order-by-order behavior}
\begin{figure}[t]
  \centering
  \includegraphics[width=0.42\textwidth]{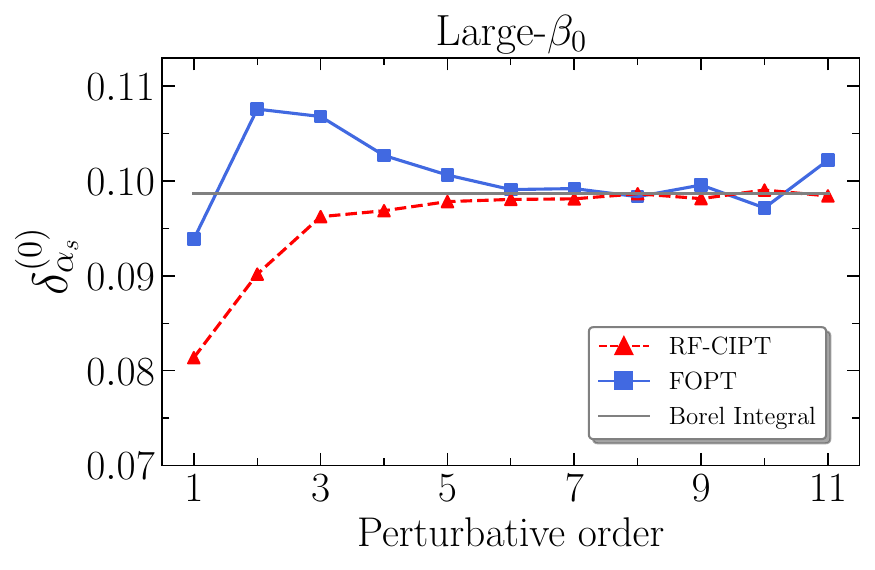}\qquad
  \includegraphics[width=0.42\textwidth]{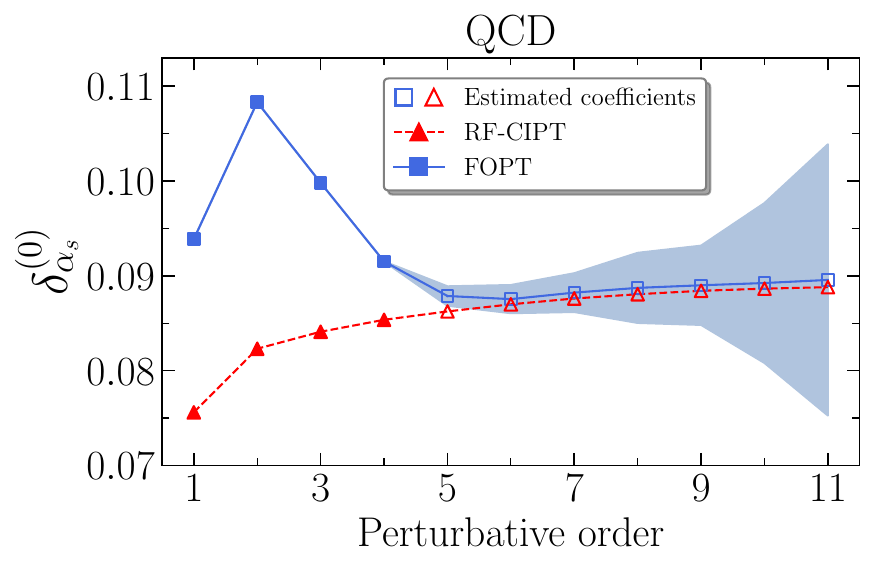}
  \caption{Order-by-order results for $\delta^{(0)}_{\alpha_s}$ at $s=(2~{\rm GeV})^2$ in FOPT (blue squares) and RF-CIPT (red triangles), in the large-$\beta_0$ limit (left) and in QCD (right). 
  The horizontal line is the Borel integral in large-$\beta_0$. 
  In QCD, terms beyond $\mathcal{O}(\alpha_s^4)$ rely on estimates of the unknown coefficients and the band shows the corresponding uncertainty of the FOPT result.
  }
  \label{fig:series}
\end{figure}

The three perspectives on the perturbative series are put together in Fig.~\ref{fig:series}. In large-$\beta_0$, the FOPT series overshoots its true value (the Borel integral) in the first orders but then stabilizes around it between orders 6 and 8, while RF-CIPT approaches it monotonically from below. In QCD, for the higher coefficients $c_{n>5,1}$, we employ estimates obtained with Padé approximants~\cite{Boito:2018rwt}. The picture in this case is qualitatively the same as in large-$\beta_0$: FOPT and RF-CIPT stabilize around the same orders and are already rather close at $\mathcal{O}(\alpha_s^5)$. These three perspectives give no indication of convergence issues, and the $\mathcal{O}(\alpha_s^4)$ result is already a reasonable approximation to the true value: pQCD appears to be under control and is unlikely to change substantially with higher-order terms.

\section{Other corrections and results for $R_{uds}$}
The only numerically relevant EM correction is the $\mathcal{O}(\alpha_{\rm EM})$ exchange of a photon between the final-state quarks; averaged over u, d and s, it gives $\delta_{\rm EM}=\alpha_{\rm EM}/(4\pi)$~\cite{Kataev:1992dg}. For $\delta_{m_q^2}$ we consider only the strange-quark mass, $m_s$, in the $\overline{\rm MS}$ scheme, for which~\cite{Gorishnii:1986pz}
\begin{equation}
\delta_{m_q^2}(s)=\frac{m_s^2(s)}{s}\left(2a_s+\frac{227}{12}\,a_s^2+\cdots\right).
\end{equation}

The description of $R(s)$ with pQCD relies on quark-hadron duality. At intermediate energies, however, the tails of higher resonances can still leave residual, exponentially damped oscillations around pQCD, which constitute the DVs. Writing the full correlator as $\Pi(s)=\Pi_{\rm OPE}(s)+\Delta(s)$, their contribution is $\rho^{\rm DVs}(s)={\rm Im}\,\Delta(s)/\pi$. Assuming a Regge-like spectrum at high energies and working in the large-$N_c$ limit, one obtains, for large $s$~\cite{Cata:2005zj, Boito:2018yvl},
\begin{equation}
\rho^{\rm DVs}_{\rm EM}(s)=\frac{5}{9}\,e^{-\delta_1-\gamma_1 s}\sin(\alpha_1+\beta_1 s)+\frac{1}{9}\,e^{-\delta_0-\gamma_0 s}\sin(\alpha_0+\beta_0 s),
\label{eq:DVs}
\end{equation}
where the isovector ($I=1$) and isoscalar ($I=0$) channels have four parameters each, and $\delta_{\rm DVs}=6\pi^2\rho^{\rm DVs}_{\rm EM}$. Based on the approximate degeneracy between the $\rho(770)$ and $\omega(782)$ spectra, we assume $\gamma_0=\gamma_1$ and $\beta_0=\beta_1$. The six remaining parameters are fixed from external information; for $I=1$, they are taken from a recent analysis of hadronic $\tau$ decays~\cite{Boito:2025pwg} and read $\delta_1=3.01(39)$, $\gamma_1=0.87(24)~{\rm GeV}^{-2}$, $\alpha_1=-1.34(73)$ and $\beta_1=3.78(38)~{\rm GeV}^{-2}$. The $I = 0$ parameters are obtained from a fit to exclusive-channel $R(s)$ data ($\sqrt{s}\leq 2~\rm GeV$)~\cite{Boito:2025qfz, Boito:2018yvl}, and amount to $\delta_0=0.96(22)$ and $\alpha_0=0.80(27)$.

\begin{table}[t]
\small
\centering
\caption{$R_{uds}$ at representative energies and the individual contributions defined in Eq.~(\ref{eq:RudsNLO}).}
\label{tab:Ruds}
\begin{tabular}{cccccc}
\hline
$\sqrt{s}$ (GeV) & $R_{uds}$ & $\delta^{(0)}_{\alpha_s}$ & $\delta_{\rm DVs}$ & $\delta_{m_q^2}$ & $\delta_{\rm EM}$\\
\hline
2.0 & 2.12(14)   & 0.0879(21) & $-0.030(69)$    & 0.000775(27)  & 0.00058\\
2.5 & 2.178(19)  & 0.0822(15) & 0.0060(93)      & 0.000377(11)  & 0.00058\\
3.0 & 2.1560(46) & 0.0776(12) & $-0.0004(19)$   & 0.0002148(54) & 0.00058\\
3.5 & 2.1491(22) & 0.0739(11) & $-0.00003(13)$  & 0.0001360(31) & 0.00058\\
\hline
\end{tabular}
\end{table}

Our results for $R_{uds}$ are given in Table~\ref{tab:Ruds} and depicted in Fig.~\ref{fig:Ruds}. The pQCD prediction, shown by the black line and red band, dominates throughout and carries a small uncertainty over the whole interval. The inclusion of DVs is displayed by the blue dashed line and blue band. Their contribution is sizable up to $2.5$~GeV, with large errors, and is negligible above $2.8$~GeV.
Remarkably, the description with DVs follows, qualitatively, the KEDR oscillations around pQCD, although the DV parameters were not fitted to these data.

\section{Comparison with data}
\begin{figure}[t]
  \centering
  \includegraphics[width=0.65\textwidth]{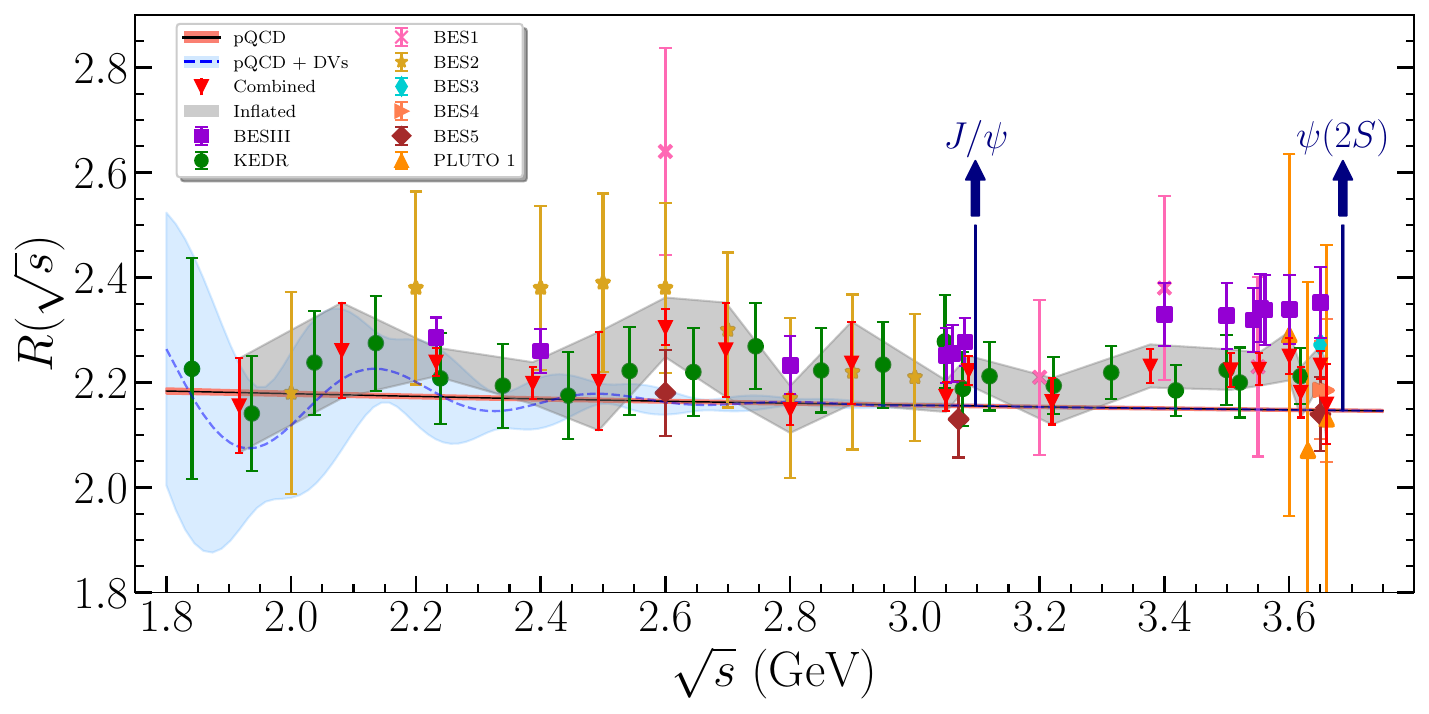}
  \caption{Inclusive $R_{uds}$ data, their combination (red triangles; gray band after error inflation), and the theoretical predictions from pQCD (black line) and pQCD + DVs (blue dashed line), both including $m_s$ and EM corrections.}
  \label{fig:Ruds}
\end{figure}

The inclusive $R_{uds}$ data come from BESIII~\cite{BESIII:2021wib}, KEDR~\cite{KEDR:2018hhr}, BES~\cite{BES:1999wbx, BES:2001ckj, BES:2006dso, BES:2006pcm, BES:2009ejh} and PLUTO~\cite{Criegee:1981qx} (older and less precise measurements are not considered here). We combined them between $1.8$ and $3.66$~GeV with the clustering algorithm of Ref.~\cite{Keshavarzi:2018mgv}. 
Besides providing a more precise data set, the combination allows one to identify conflicting measurements through the $\chi^2$ of each cluster; local tensions are accounted for by error inflation. The 56 data points are combined into 19 clusters, with $\chi^2/{\rm d.o.f.}=41.67/37=1.13$, corresponding to a $p$-value of $27.5\%$, and the smallest local $p$-value is $6.6\%$. The data sets are, therefore, mutually compatible.

Locally (Fig.~\ref{fig:Ruds}), the KEDR data lie systematically above pQCD but agree with it within $2\sigma$, as do the BES data in general. The BESIII data are always above pQCD, with eight points at about $3\sigma$, mostly for $\sqrt{s}\geq3.4$~GeV, where they are highly correlated, so that these deviations are not independent; the inclusion of DVs reduces the tension only for the first two points. The combined data differ from theory by at most $2.4\sigma$, at $\sqrt{s}=2.6$~GeV. 

As an additional consistency check, we fitted $\alpha_s$ to the inclusive $R_{uds}$ data in the
interval $1.8\leq\sqrt{s}\leq3.66$~GeV (see Ref.~\cite{Kataev:2026gea} for a related analysis), using either the individual data sets (56 points) or the
combined data (19 clusters). We employed the theory prediction of Eq.~(\ref{eq:RudsNLO}), with
$\delta^{(0)}_{\alpha_s}$ in FOPT and including the DV contribution, whose parametric uncertainty
is treated as a correlated theory error. Including the fifth-order term, with $c_{5,1}=280$, we
obtain
\begin{equation}
\left\{
\begin{aligned}
&\alpha_s(M_Z^2)=0.1303^{+0.0037}_{-0.0092}\,, && (\text{individual data sets})\\
&\alpha_s(M_Z^2)=0.1318^{+0.0032}_{-0.0084}\,, && (\text{combined data}),
\end{aligned}
\right.
\label{eq:as_ext_c51}
\end{equation}
where the uncertainties include the experimental and DV errors. 
These values lie about $1.3\sigma$ and $1.4\sigma$, respectively, from the PDG average,
$\alpha_s(M_Z^2)=0.1180(9)$~\cite{ParticleDataGroup:2024cfk}, where the number of standard
deviations is estimated as $\sqrt{\Delta\chi^2}$, with
$\Delta\chi^2=\chi^2(\alpha_s^{\rm PDG})-\chi^2_{\rm min}$.
Truncating the series at $\mathcal{O}(\alpha_s^4)$, i.e., keeping only the analytically known
coefficients, lowers the central values to $0.1235^{+0.0145}_{-0.0079}$ and
$0.1229^{+0.0169}_{-0.0080}$, within $0.7\sigma$ of the PDG average.\footnote{Without the DV
contribution, both data sets give $\alpha_s(M_Z^2)=0.1271^{+0.0049}_{-0.0080}$, about $1.1\sigma$
from the PDG average, and $0.1245^{+0.0095}_{-0.0076}$ at $\mathcal{O}(\alpha_s^4)$, about
$0.9\sigma$ from it.} The quality of the fits is, however, poor: $\chi^2/{\rm d.o.f.}=87.1/55$ and
$45.1/18$ for the individual and combined data, essentially unchanged at
$\mathcal{O}(\alpha_s^4)$, which corresponds to $p$-values of about $0.4\%$ and $0.04\%$. Given the scarcity of the data and their large uncertainties, this is not a competitive
determination of $\alpha_s$, but rather a consistency check. In particular, the quoted
uncertainties do not include other sources usually considered in $\alpha_s$ extractions, such as variations of the renormalization scale, or the choice of matching
thresholds in the running to $M_Z$.

\begin{figure}[t]
  \centering
  \begin{minipage}[c]{0.3\textwidth}
    \centering
    \includegraphics[width=\textwidth]{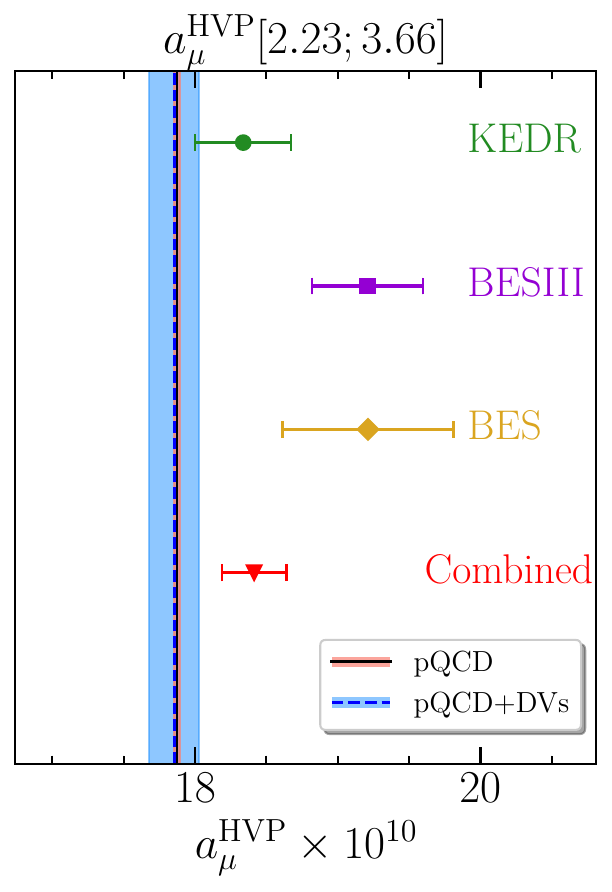}
  \end{minipage}
  \qquad
  \begin{minipage}[c]{0.35\textwidth}
    \centering\small
    \begin{tabular}{lcc}
    \hline
     & $\amuHVP\times10^{10}$ & discrepancy \\
    \hline
    pQCD     & 17.858(23) & --- \\
    pQCD $+$ DVs   & 17.84(18)  & --- \\
    BESIII  & 19.21(39) & $3.4\sigma$ [$3.2\sigma$]\\
    KEDR     & 18.34(34) & $1.4\sigma$ [$1.3\sigma$]\\
    BES      & 19.21(60) & $2.2\sigma$ [$2.2\sigma$]\\
    Combined & 18.42(23) & $2.4\sigma$ [$2.0\sigma$]\\
    \hline
    \end{tabular}
  \end{minipage}
  \caption{$\amuHVP$ for $2.23 \leq \sqrt{s} \leq 3.66$~GeV from theory and data. The table gives the discrepancies with respect to pQCD [pQCD + DVs].}
  \label{fig:amu}
\end{figure}

Finally, we compare the integrated contributions to $\amuHVP$ for $2.23\leq \sqrt{s} \leq 3.66~\rm GeV$, the interval covered by BESIII (Fig.~\ref{fig:amu}). KEDR is compatible with pQCD and pQCD $+$ DVs within $1.4\sigma$ and $1.3\sigma$, respectively, while the combined result, more precise than KEDR, differs by $2.4\sigma$ from pQCD and $2.0\sigma$ from pQCD $+$ DVs.
The BESIII result exceeds theory by more than~$3\sigma$.

\section{Conclusions}
We found no indication of convergence issues in the pQCD description of $R_{uds}$ (within the usual asymptotic-series framework): higher-order estimates in QCD, the large-$\beta_0$ limit, and the agreement between FOPT and RF-CIPT all~indicate that the $\mathcal{O}(\alpha_s^4)$ result is already a reasonable approximation to the true value of the~series, leaving very little room for changes in the theory prediction. DVs can be sizable below $2.5$~GeV, where they improve the agreement with data, partly due to their large errors, but~are negligible above $2.8$~GeV. The available data sets are mutually compatible, and the combined results for $R_{uds}$ and $\amuHVP$ are compatible with theory (within $2.4\sigma$). The BESIII data, however, lead to a contribution to $\amuHVP$ more than $3\sigma$ above theory, and we could not find any mechanism to account for this tension, in particular for $\sqrt{s}\geq3.4$~GeV, where DVs are tiny. 

\section*{Acknowledgements}
We thank Andrei Kataev for encouraging us to present at the QCD at the Extremes 2026 conference. DB's work was supported by the São Paulo Research Foundation (FAPESP) grant No.~2021/06756-6 and by CNPq grant No.~303553/2025-1. MC's work was supported by Coordenação de Aperfeiçoamento de Pessoal de Nível Superior (CAPES), Finance Code 001.

\bibliographystyle{QCDEX2026}
\bibliography{QCDEX2026}

@article{Kataev:2026gea,
    author = "Kataev, A. L. and Todyshev, K. Yu.",
    title = "{Perturbative QCD fitting of KEDR and BESIII $e^+e^-$ data for $R(s)$ and $\alpha_s$ determination}",
    eprint = "2603.29803",
    archivePrefix = "arXiv",
    primaryClass = "hep-ph",
    doi = "10.54546/100801",
    journal = "Natural Sci. Rev.",
    volume = "3",
    number = "8",
    pages = "100801",
    year = "2026"
}

@article{Gorishnii:1986pz,
    author = "Gorishnii, S. G. and Kataev, A. L. and Larin, S. A.",
    title = "{Three Loop Corrections of Order $\mathcal{O}(m^2)$ to the Correlator of Electromagnetic Quark Currents}",
    doi = "10.1007/BF02727185",
    journal = "Nuovo Cim. A",
    volume = "92",
    pages = "119--131",
    year = "1986"
}

@article{Kataev:1992dg,
    author = "Kataev, A. L.",
    title = "{Higher order $\mathcal{O}(\alpha^2)$ and $\mathcal{O}(\alpha\alpha_s)$ corrections to  $\sigma_{\rm tot}(e^+e^-\to{\rm hadrons})$ and $Z$ boson decay rate}",
    reportNumber = "CERN-TH-6465-92",
    doi = "10.1016/0370-2693(92)91901-K",
    journal = "Phys. Lett. B",
    volume = "287",
    pages = "209--212",
    year = "1992"
}

@article{Beneke:1998ui,
    author = "Beneke, M.",
    title = "{Renormalons}",
    eprint = "hep-ph/9807443",
    archivePrefix = "arXiv",
    reportNumber = "CERN-TH-98-233",
    doi = "10.1016/S0370-1573(98)00130-6",
    journal = "Phys. Rept.",
    volume = "317",
    pages = "1--142",
    year = "1999"
}

@article{Broadhurst:1994se,
    author = "Broadhurst, David J. and Grozin, A. G.",
    title = "{Matching QCD and heavy-quark effective theory heavy-light currents at two loops and beyond}",
    eprint = "hep-ph/9410240",
    archivePrefix = "arXiv",
    reportNumber = "OUT-4102-52",
    doi = "10.1103/PhysRevD.52.4082",
    journal = "Phys. Rev. D",
    volume = "52",
    pages = "4082--4098",
    year = "1995"
}

@article{Boito:2018rwt,
    author = "Boito, Diogo and Masjuan, Pere and Oliani, Fabio",
    title = "{Higher-order QCD corrections to hadronic $\tau$ decays from Pad\'e approximants}",
    eprint = "1807.01567",
    archivePrefix = "arXiv",
    primaryClass = "hep-ph",
    doi = "10.1007/JHEP08(2018)075",
    journal = "JHEP",
    volume = "08",
    pages = "075",
    year = "2018"
}

@article{Caprini:2019kwp,
    author = "Caprini, Irinel",
    title = "{Higher-order perturbative coefficients in QCD from series acceleration by conformal mappings}",
    eprint = "1908.06632",
    archivePrefix = "arXiv",
    primaryClass = "hep-ph",
    doi = "10.1103/PhysRevD.100.056019",
    journal = "Phys. Rev. D",
    volume = "100",
    number = "5",
    pages = "056019",
    year = "2019"
}

@article{BESIII:2021wib,
    author = "Ablikim, M. and others",
    collaboration = "BESIII",
    title = "{Measurement of the Cross Section for $e^{+}e^{-}\to$ Hadrons at Energies from 2.2324 to 3.6710~GeV}",
    eprint = "2112.11728",
    archivePrefix = "arXiv",
    primaryClass = "hep-ex",
    doi = "10.1103/PhysRevLett.128.062004",
    journal = "Phys. Rev. Lett.",
    volume = "128",
    number = "6",
    pages = "062004",
    year = "2022"
}

@article{KEDR:2018hhr,
    author = "Anashin, V. V. and others",
    collaboration = "KEDR",
    title = "{Precise measurement of $R_{\text{uds}}$ and $R$ between 1.84 and 3.72 GeV at the KEDR detector}",
    eprint = "1805.06235",
    archivePrefix = "arXiv",
    primaryClass = "hep-ex",
    doi = "10.1016/j.physletb.2018.11.012",
    journal = "Phys. Lett. B",
    volume = "788",
    pages = "42--51",
    year = "2019"
}

@article{Boito:2020lyp,
    author = "Boito, Diogo and Mateu, Vicent",
    title = "{Precise determination of $\alpha_s$ from relativistic quarkonium sum rules}",
    eprint = "2001.11041",
    archivePrefix = "arXiv",
    primaryClass = "hep-ph",
    reportNumber = "IFT-UAM/CSIC-19-164",
    doi = "10.1007/JHEP03(2020)094",
    journal = "JHEP",
    volume = "03",
    pages = "094",
    year = "2020"
}

@article{Chetyrkin:2009fv,
    author = "Chetyrkin, K. G. and Kühn, J. H. and Maier, A. and Maierhofer, P. and Marquard, P. and Steinhauser, M. and Sturm, C.",
    title = "{Charm and Bottom Quark Masses: An Update}",
    eprint = "0907.2110",
    archivePrefix = "arXiv",
    primaryClass = "hep-ph",
    reportNumber = "TTP09-16, SFB-CPP-09-49",
    doi = "10.1103/PhysRevD.80.074010",
    journal = "Phys. Rev. D",
    volume = "80",
    pages = "074010",
    year = "2009"
}

@article{Beneke:2012vb,
    author = "Beneke, Martin and Boito, Diogo and Jamin, Matthias",
    title = "{Perturbative expansion of $\tau$ hadronic spectral function moments and $\alpha_s$ extractions}",
    eprint = "1210.8038",
    archivePrefix = "arXiv",
    primaryClass = "hep-ph",
    reportNumber = "UAB-FT-723, TUM-HEP-863-12",
    doi = "10.1007/JHEP01(2013)125",
    journal = "JHEP",
    volume = "01",
    pages = "125",
    year = "2013"
}

@article{Boito:2020hvu,
    author = "Boito, D. and Oliani, F.",
    title = "{Renormalons in integrated spectral function moments and $\alpha_s$ extractions}",
    eprint = "2002.12419",
    archivePrefix = "arXiv",
    primaryClass = "hep-ph",
    doi = "10.1103/PhysRevD.101.074003",
    journal = "Phys. Rev. D",
    volume = "101",
    number = "7",
    pages = "074003",
    year = "2020"
}

@article{Beneke:2008ad,
    author = "Beneke, Martin and Jamin, Matthias",
    title = "{$\alpha_s$ and the $\tau$ hadronic width: fixed-order, contour-improved and higher-order perturbation theory}",
    eprint = "0806.3156",
    archivePrefix = "arXiv",
    primaryClass = "hep-ph",
    reportNumber = "PITHA-08-11, UAB-FT-648",
    doi = "10.1088/1126-6708/2008/09/044",
    journal = "JHEP",
    volume = "09",
    pages = "044",
    year = "2008"
}

@article{Benitez-Rathgeb:2022hfj,
    author = "Benitez-Rathgeb, Miguel A. and Boito, Diogo and Hoang, Andr\'e H. and Jamin, Matthias",
    title = "{Reconciling the contour-improved and fixed-order approaches for \ensuremath{\tau} hadronic spectral moments. Part II. Renormalon norm and application in \ensuremath{\alpha}$_{s}$ determinations}",
    eprint = "2207.01116",
    archivePrefix = "arXiv",
    primaryClass = "hep-ph",
    reportNumber = "UWThPh-2022-7",
    doi = "10.1007/JHEP09(2022)223",
    journal = "JHEP",
    volume = "09",
    pages = "223",
    year = "2022"
}

@article{Benitez-Rathgeb:2022yqb,
    author = "Benitez-Rathgeb, Miguel A. and Boito, Diogo and Hoang, Andre H. and Jamin, Matthias",
    title = "{Reconciling the contour-improved and fixed-order approaches for \ensuremath{\tau} hadronic spectral moments. Part I. Renormalon-free gluon condensate scheme}",
    eprint = "2202.10957",
    archivePrefix = "arXiv",
    primaryClass = "hep-ph",
    reportNumber = "UWThPh-2022-2",
    doi = "10.1007/JHEP07(2022)016",
    journal = "JHEP",
    volume = "07",
    pages = "016",
    year = "2022"
}

@article{Boito:2025pwg,
    author = "Boito, Diogo and Eiben, Aaron and Golterman, Maarten and Maltman, Kim and Mansur, Lucas M. and Peris, Santiago",
    title = "{Strong coupling from hadronic \ensuremath{\tau}-decay data including $\tau\to\pi^-\pi^0\nu_\tau$ from Belle}",
    eprint = "2502.08147",
    archivePrefix = "arXiv",
    primaryClass = "hep-ph",
    doi = "10.1103/PhysRevD.111.074010",
    journal = "Phys. Rev. D",
    volume = "111",
    number = "7",
    pages = "074010",
    year = "2025"
}

@article{Boito:2016pwf,
    author = "Boito, Diogo and Jamin, Matthias and Miravitllas, Ramon",
    title = "{Scheme Variations of the QCD Coupling and Hadronic \ensuremath{\tau} Decays}",
    eprint = "1606.06175",
    archivePrefix = "arXiv",
    primaryClass = "hep-ph",
    doi = "10.1103/PhysRevLett.117.152001",
    journal = "Phys. Rev. Lett.",
    volume = "117",
    number = "15",
    pages = "152001",
    year = "2016"
}

@article{Baikov:2008jh,
      author         = "Baikov, P. A. and Chetyrkin, K. G. and Kühn, Johann H.",
      title          = "{Order $\alpha_s^4$ QCD Corrections to $Z$ and $\tau$ Decays}",
      journal        = "Phys. Rev. Lett.",
      volume         = "101",
      year           = "2008",
      pages          = "012002",
      doi            = "10.1103/PhysRevLett.101.012002",
      eprint         = "0801.1821",
      archivePrefix  = "arXiv",
      primaryClass   = "hep-ph",
      reportNumber   = "SFB-CPP-08-04, TTP08-01",
      SLACcitation   = "%%CITATION = ARXIV:0801.1821;%%"
}

@article{Herzog:2017dtz,
    author = "Herzog, F. and Ruijl, B. and Ueda, T. and Vermaseren, J. A. M. and Vogt, A.",
    title = "{On Higgs decays to hadrons and the R-ratio at N$^{4}$LO}",
    eprint = "1707.01044",
    archivePrefix = "arXiv",
    primaryClass = "hep-ph",
    reportNumber = "NIKHEF-2017-029, LTH-1136",
    doi = "10.1007/JHEP08(2017)113",
    journal = "JHEP",
    volume = "08",
    pages = "113",
    year = "2017"
}

@article{Keshavarzi:2018mgv,
    author = "Keshavarzi, Alexander and Nomura, Daisuke and Teubner, Thomas",
    title = "{Muon $g-2$ and $\alpha(M_Z^2)$: a new data-based analysis}",
    eprint = "1802.02995",
    archivePrefix = "arXiv",
    primaryClass = "hep-ph",
    reportNumber = "LTH 1153, KEK-TH-2035, LTH-1153, YITP-18-09, LTH 1153; KEK-TH-2035; YITP-18-09",
    doi = "10.1103/PhysRevD.97.114025",
    journal = "Phys. Rev. D",
    volume = "97",
    number = "11",
    pages = "114025",
    year = "2018"
}

@article{Brodsky:1967sr,
    author = "Brodsky, Stanley J. and de Rafael, Eduardo",
    title = "{Suggested boson-lepton pair couplings and the anomalous magnetic moment of the muon}",
    reportNumber = "SLAC-PUB-0366",
    doi = "10.1103/PhysRev.168.1620",
    journal = "Phys. Rev.",
    volume = "168",
    pages = "1620--1622",
    year = "1968"
}

@article{Broadhurst:1992si,
    author = "Broadhurst, David J.",
    title = "{Large N expansion of QED: Asymptotic photon propagator and contributions to the muon anomaly, for any number of loops}",
    reportNumber = "OUT-4102-42",
    doi = "10.1007/BF01560355",
    journal = "Z. Phys. C",
    volume = "58",
    pages = "339--346",
    year = "1993"
}

@article{Aliberti:2025beg,
    author = "Aliberti, R. and others",
    title = "{The anomalous magnetic moment of the muon in the Standard Model: an update}",
    eprint = "2505.21476",
    archivePrefix = "arXiv",
    primaryClass = "hep-ph",
    reportNumber = "CERN-TH-2025-101, FERMILAB-PUB-25-0344-T, INT-PUB-25-015, IPARCOS-UCM-25-029, KEK Preprint 2025-22, LTH 1403, MITP-25-037, UWThPh 2025-15, UWThPh
  2025-15, ZU-TH 37/25, IPARCOS-UCM-25-029",
    doi = "10.1016/j.physrep.2025.08.002",
    journal = "Phys. Rept.",
    volume = "1143",
    pages = "1--158",
    year = "2025"
}

@article{Cata:2005zj,
    author = "Cat\`a, O. and Golterman, M. and Peris, S.",
    title = "{Duality violations and spectral sum rules}",
    eprint = "hep-ph/0506004",
    archivePrefix = "arXiv",
    doi = "10.1088/1126-6708/2005/08/076",
    journal = "JHEP",
    volume = "08",
    pages = "076",
    year = "2005"
}

@article{ParticleDataGroup:2024cfk,
    author = "Navas, S. and others",
    collaboration = "Particle Data Group",
    title = "{Review of particle physics}",
    doi = "10.1103/PhysRevD.110.030001",
    journal = "Phys. Rev. D",
    volume = "110",
    number = "3",
    pages = "030001",
    year = "2024"
}

@article{Criegee:1981qx,
    author = "Criegee, Lutz and Knies, Gerhard",
    title = "{Review of $e^+ e^-$ Experiments With Pluto From $3$~GeV to $31$~GeV}",
    reportNumber = "DESY-81-044",
    doi = "10.1016/0370-1573(82)90012-6",
    journal = "Phys. Rept.",
    volume = "83",
    pages = "151--280",
    year = "1982"
}

@article{BES:1999wbx,
    author = "Bai, J. Z. and others",
    collaboration = "BES",
    title = "{Measurement of the total cross-section for hadronic production by $e^+e^-$ annihilation at energies between 2.6-5~GeV}",
    eprint = "hep-ex/9908046",
    archivePrefix = "arXiv",
    reportNumber = "SLAC-REPRINT-1999-087",
    doi = "10.1103/PhysRevLett.84.594",
    journal = "Phys. Rev. Lett.",
    volume = "84",
    pages = "594--597",
    year = "2000"
}

@article{BES:2001ckj,
    author = "Bai, J. Z. and others",
    collaboration = "BES",
    title = "{Measurements of the cross-section for $e^+e^-\to$ hadrons at center-of-mass energies from $2$ to $5$~GeV}",
    eprint = "hep-ex/0102003",
    archivePrefix = "arXiv",
    reportNumber = "SLAC-PUB-8938",
    doi = "10.1103/PhysRevLett.88.101802",
    journal = "Phys. Rev. Lett.",
    volume = "88",
    pages = "101802",
    year = "2002"
}

@article{BES:2006dso,
    author = "Ablikim, M. and others",
    collaboration = "BES",
    title = "{Measurements of the cross-sections for $e^+e^-\to$ hadrons at $3.650, 3.6648, 3.773$~GeV and the branching fraction for $\psi(3770)\to$ non-$D\bar{D}$}",
    eprint = "hep-ex/0605105",
    archivePrefix = "arXiv",
    doi = "10.1016/j.physletb.2006.08.049",
    journal = "Phys. Lett. B",
    volume = "641",
    pages = "145--155",
    year = "2006"
}

@article{BES:2006pcm,
    author = "Ablikim, M. and others",
    collaboration = "BES",
    title = "{Measurements of the continuum $R_{\rm uds}$ and $R$ values in $e^+e^-$ annihilation in the energy region between $3.650$ and $3.872$~GeV}",
    eprint = "hep-ex/0612054",
    archivePrefix = "arXiv",
    doi = "10.1103/PhysRevLett.97.262001",
    journal = "Phys. Rev. Lett.",
    volume = "97",
    pages = "262001",
    year = "2006"
}

@article{BES:2009ejh,
    author = "Ablikim, M. and others",
    collaboration = "BES",
    title = "{$R$ value measurements for $e^+e^-$ annihilation at $2.60, 3.07$ and $3.65$~GeV}",
    eprint = "0903.0900",
    archivePrefix = "arXiv",
    primaryClass = "hep-ex",
    doi = "10.1016/j.physletb.2009.05.055",
    journal = "Phys. Lett. B",
    volume = "677",
    pages = "239--245",
    year = "2009"
}

@article{Boito:2018yvl,
    author = "Boito, Diogo and Golterman, Maarten and Keshavarzi, Alexander and Maltman, Kim and Nomura, Daisuke and Peris, Santiago and Teubner, Thomas",
    title = "{Strong coupling from $e^+e^-\to$ hadrons below charm}",
    eprint = "1805.08176",
    archivePrefix = "arXiv",
    primaryClass = "hep-ph",
    reportNumber = "KEK-TH-2049, LTH-1156",
    doi = "10.1103/PhysRevD.98.074030",
    journal = "Phys. Rev. D",
    volume = "98",
    number = "7",
    pages = "074030",
    year = "2018"
}

@article{Boito:2025qfz,
    author = "Boito, Diogo and Caram, Marcelle",
    title = "{Perturbative QCD below charm threshold: Theory and tensions with $e^+e^-$ data}",
    eprint = "2509.12956",
    archivePrefix = "arXiv",
    primaryClass = "hep-ph",
    doi = "10.1103/dtg5-ghdx",
    journal = "Phys. Rev. D",
    volume = "112",
    number = "9",
    pages = "094052",
    year = "2025",
    note = "[Erratum: Phys. Rev. D \textbf{114}, 059902 (2026)]"
}

\end{document}